# Modification of the Unit-Cell Scattering Power Formalism for Mixed and Partial Site Occupancies

Zhihui WANG[1], Meng HE[2] and Hui LI[1]*

[1] Institute of Microstructure and Property of Advanced Materials, Faculty of Materials and Manufacturing, Beijing University of Technology, Beijing, 100124, People’s Republic of China,

[2] CAS Key Laboratory of Nanosystem and Hierarchical Fabrication, CAS Center for Excellence in Nanoscience, National Center for Nanoscience and Technology, Beijing, 100190, People’s Republic of China, and University of the Chinese Academy of Sciences, Beijing, 100049, People’s Republic of China.

*Correspondence e-mail: huilicn1973@gmail.com

## Abstract

The unit-cell scattering power (UCSP) formalism provides a theoretical framework for evaluating the coherent scattering power of crystalline materials. However, its original formulation does not explicitly account for the coherent cross terms arising when different elements share the same crystallographic site or for the reduction in scattering power caused by partial site occupancy. In this work, the UCSP formalism is modified to incorporate site occupancy factors by summing occupancy-weighted atomic scattering amplitudes before taking their squared modulus. Vacancies are treated as components with zero atomic scattering factor, allowing mixed occupancy and partial occupancy to be described within a unified framework. The modified expression is evaluated using four representative inorganic crystal structures containing substitutional disorder, partial occupancy, or both. The calculated unit-cell scattering powers are compared with values obtained from the corresponding CIF structural models. In all four cases, the modified expression substantially reduces the deviations from the CIF-based reference values compared with the original UCSP expression. The results demonstrate the importance of explicitly accounting for site occupancies when calculating the unit-cell scattering power of disordered crystalline materials. This modification extends the applicability of the UCSP formalism to structures with mixed and partially occupied crystallographic sites and provides a theoretical basis for its application to quantitative phase analysis of such materials.

**Synopsis**

A modification of the unit-cell scattering power (UCSP) formalism is proposed to account for mixed and partial occupancies of crystallographic sites. Four representative inorganic crystal structures demonstrate that the modified expression substantially improves the calculation of unit-cell scattering power compared with the original formulation.

# 1. Introduction

Structural disorder is widespread in inorganic crystalline materials. Unlike ideal ordered crystals, in which each crystallographic site is fully occupied by a specific element, disordered crystals may exhibit several elements sharing the same crystallographic site, partially occupied sites, or atomic distributions over multiple crystallographic positions. Such configurations are commonly described by site occupancy factors in crystallographic information files (CIFs). Partial occupancy not only reflects the complexity of atomic distributions in crystal structures but also affects the average electron-density distribution and, consequently, the diffraction intensities. Therefore, the appropriate treatment of partial and mixed occupancies is an important theoretical consideration when estimating the scattering power of crystals from their chemical compositions.

In recent years, theoretical methods based on total coherent scattering power have provided new approaches to quantitative phase analysis when complete crystal structure information is unavailable. Li et al. (2022) proposed the unit-cell scattering power (UCSP) method, which uses Parseval's theorem to relate the sum of squared structure-factor amplitudes over reciprocal space to the integral of the squared electron density within a unit cell. Under the independent atom approximation, the total scattering power of a unit cell is expressed as the sum of the scattering powers of its constituent atoms. This method does not require specific atomic coordinates and provides a theoretical basis for estimating the total coherent scattering power of a crystal from its chemical composition. Subsequently, Li and He (2023) applied the UCSP method to the theoretical calculation of reference intensity ratios (RIRs), further extending its application to quantitative analysis by powder diffraction. Building on this approach, Wang and Spratt (2025) developed the molecular scattering power (MSP) method. By constructing a virtual unit cell containing a single atom, the method expresses the scattering power of a formula unit as the sum of the scattering powers of its constituent atoms, thereby eliminating the need for the original unit cell parameters, unit cell volume, and number of formula units per unit cell when calculating the scattering power of a target phase. These developments have made it possible to estimate the total coherent scattering power of a phase primarily from its chemical composition, even when complete crystal structure information is unavailable.

During the application of the original UCSP formalism to a large collection of inorganic crystal structures, a limitation in its treatment of atomic occupancy was identified. Specifically, the original formulation treats the scattering powers of constituent atoms additively and does not explicitly account for the coherent cross terms arising from different elements sharing the same crystallographic site. For a crystallographic site fully occupied by a single element, the additive treatment is consistent with the original UCSP formulation. However, when two or more elements share the same crystallographic site, the contribution of that site to diffraction from the average crystal structure should be determined by the squared modulus of the occupancy-weighted sum of their scattering amplitudes, rather than by simply adding their individual scattering powers. Similarly, when a crystallographic site is partially occupied by a single element, the contribution of that site to the coherent Bragg scattering from the average structure is proportional to the squared modulus of its occupancy-weighted scattering amplitude. Therefore, an explicit treatment of site occupancy is needed to account for mixed occupancies and vacancies within the existing UCSP theoretical framework.

It is important to distinguish the diffraction contribution associated with the average crystal structure from the diffuse scattering arising from local deviations and correlations in disordered structures. Bragg intensities primarily reflect the spatially averaged electron-density distribution, whereas diffuse scattering contains additional information about local disorder and correlations between atomic positions (Welberry and Goossens, 2014; Keen and Goodwin, 2015; Welberry and Weber, 2016). Accordingly, the present modification focuses on the coherent Bragg scattering contribution described by the average crystallographic structure, rather than attempting to account for diffuse scattering associated with local occupational correlations.

This issue has a broad practical context. Antypov et al. (2025) conducted a systematic classification and statistical analysis of structural disorder in inorganic crystalline materials based on crystallographic information files (CIFs) from the Inorganic Crystal Structure Database (ICSD). Their study indicated that approximately 50% of entries in the ICSD exhibit some form of structural disorder. In a further analysis using overlapping disorder categories, they found that 49.0% of the compounds exhibit substitutional disorder, 20.5% exhibit vacancy disorder, and 8.6% exhibit positional disorder. These categories are not mutually exclusive. In addition, positional disorder in their classification refers specifically to crystallographic sites that are too close to be occupied simultaneously, which is narrower than the general meaning of the term. These statistics highlight the prevalence of structural disorder in inorganic crystalline materials, particularly substitutional and vacancy disorder, which are directly relevant to the partial-occupancy problem addressed in this work. Neglecting these occupancy effects may limit the applicability and reliability of UCSP-based scattering power estimates for such materials.

Motivated by these considerations, the present work introduces crystallographic site occupancy factors into the existing UCSP theoretical framework, within the independent atom approximation, and derives modified expressions for calculating scattering power in structures containing partial and mixed occupancies. Two cases are considered in particular: (i) how to calculate the coherent scattering contribution of a crystallographic site occupied by multiple atomic species according to their respective occupancy factors; and (ii) how to account for the effect of unoccupied fractions of crystallographic sites. Four disordered crystal structures with different occupancy characteristics are then selected as examples. The results obtained using the modified and original formulations are compared with reference values calculated from the corresponding crystal structure models to assess the accuracy and effectiveness of the modified expressions for these cases. The applicability and limitations of the modified expressions for different types of partial and mixed occupancies are also discussed.

The remainder of this paper is organized as follows. Section 2 presents the modified UCSP expressions for partial and mixed occupancies and their derivation. Section 3 examines four crystal structures with different occupancy characteristics and evaluates the modified expressions by comparing the calculated scattering powers with both the original UCSP results and reference values obtained from the corresponding crystal structure models. Section 4 discusses the effects of different types of structural disorder on the scattering power correction and examines the applicability and limitations of the modified expressions. Finally, Section 5 summarizes the main conclusions of this work.

## 2. Method

The theoretical study of the total coherent scattering power of crystals can be traced back to the work of Kartha (1953). He established the mathematical relationship between the sum of squared structure-factor amplitudes and the integral of the squared crystal electron density, and applied it to the calculation of scale factors in crystal structure analysis. In 2022, Li et al. proposed the unit-cell scattering power (UCSP) method based on this mathematical relationship to estimate the total coherent scattering power of crystals. The original UCSP formalism treats the scattering contributions of individual atoms independently. However, when multiple atomic species partially occupy the same crystallographic site, their average scattering amplitudes must be weighted by their respective site occupancies before squaring.

Because the structure factor and the crystal electron density are related by a Fourier transform:

$$\rho_{crystal}(r) = \frac{1}{V_{cell}} \sum_{H} F_{H} \exp(-2\pi i H \cdot r) \tag{1}$$

where r represents the position vector of an arbitrary point in the real-space grid within the unit cell.

According to Parseval's theorem:

$$\frac{1}{V_{cell}} \sum_{H} |F_{H}|^{2} = \int_{V_{cell}} \rho_{crystal}^{2}(r) dr \tag{2}$$

And:

$$\rho_{crystal}(r) = \sum_{i} \rho_{atom,i}(r) \tag{3}$$

where $i$ denotes the $i$th crystallographic site in the unit cell.

$$\rho_{crystal}^{2}(r) = \left( \sum_{i} \rho_{atom,i}(r) \right)^{2} \tag{4}$$

Under the independent atom model (IAM), and with the cross terms arising from the overlap of electron densities at distinct crystallographic sites neglected, Eq. (4) can be approximated as:

$$\left( \sum_{i} \rho_{atom,i}(r) \right)^{2} \approx \sum_{i}^{N} \rho_{atom,i}^{2}(r) \tag{5}$$

Furthermore:

$$\rho_{atom,i}(r) = \frac{1}{V_{cell}} \sum_{H} f_{H,i} \exp[-2\pi i H \cdot (r - r_{i})] \tag{6}$$

Where $f_{H,i}$ is the atomic scattering factor associated with the $i$th crystallographic site for reflection $H$.

According to Parseval's theorem:

$$\frac{1}{V_{cell}}\sum_H \left|f_{H,i}\right|^2 = \int_{V_{cell}} \rho_{atom,i}^2(r)dr \tag{7}$$

Integrating Eq. (5) over the unit cell volume and applying Eq. (7), followed by Eq. (2), gives:

$$\sum_H |F_H|^2 \approx \sum_H \sum_i \left|f_{H,i}\right|^2 \tag{8}$$

Equation (8) is the fundamental expression of the original UCSP method. It indicates that, under the above approximation, the total coherent scattering power of a unit cell can be expressed as the sum of the scattering powers of its constituent atoms and is independent of their specific atomic positions.

When atomic site occupancies are considered, the same crystallographic site may be occupied by two or more different atomic species, or may be partially unoccupied. In the latter case, a vacancy can be treated as a component with an atomic scattering factor of zero. Assuming that the $i$th crystallographic site is occupied by one or more atomic species, possibly together with a vacancy component, with corresponding occupancy factors $w_{i,j}$, the contribution of this site to the average crystal electron density is obtained by summing the electron densities of these components weighted by their respective occupancy factors. Accordingly, the average electron density associated with this crystallographic site can be expressed as:

$$\rho_{atom,i}(r) = \frac{1}{V_{cell}} \sum_{H} \left( \sum_{j} w_{i,j} f_{H,i,j} \right) \cdot \exp\left[ -2\pi i H \cdot (r - r_i) \right] \tag{9}$$

where $f_{H,i,j}$ is the atomic scattering factor of the corresponding atomic species for reflection $H$. For a vacancy component, its atomic scattering factor is defined as zero, i.e., $f_{H,i,j} = 0$. The occupancy factors satisfy $0 \leq w_{i,j} \leq 1$, When the vacancy component is included explicitly, the occupancy factors of all components at a given site sum to unity; otherwise, their sum may be less than unity, with the unoccupied fraction implicitly representing vacancies. Therefore, both single-element partial occupancy and multi-element mixed occupancy, with or without vacancies, can be treated within the same framework using Eq. (9).

Substituting Eq. (9) into the preceding derivation gives the relationship between the structure factors and atomic scattering factors with the effects of site occupancies taken into account:

$$\sum_{H} |F_H|^2 \approx \sum_{H} \left( \sum_{s \in U} \left| f_{H,s} \right|^2 + \sum_{q \in P} \left| \sum_{j \in q} w_{q,j} f_{H,q,j} \right|^2 \right) \tag{10}$$

where $U$ represents the set of crystallographic sites fully occupied by a single element, and $P$ represents the set of sites exhibiting mixed or partial occupancy. Here, $q$ denotes a crystallographic site in $P$, and $j$ denotes the $j$th component occupying site q, including a vacancy component when present. The summation over sites in the equation is performed by counting the actual crystallographic sites within the unit cell. When crystallographic independent sites are used, the corresponding multiplicities must be taken into account.

Equation (10) indicates that the scattering power of a crystallographic site fully occupied by a single element is still calculated according to the original UCSP method. For sites exhibiting mixed or partial occupancy, however, the atomic scattering amplitudes must first be weighted by their respective occupancy factors and summed before calculating the squared modulus. In particular, when a site is partially occupied by a single element with an occupancy factor $w$, while the remaining fraction is vacant, its coherent scattering contribution is proportional to $w^2|f_H|^2$, rather than $|f_H|^2$ as in the original method.

It should be noted that the modified expressions proposed in this work are intended to describe the coherent Bragg scattering contribution of the average crystal structure. Diffuse scattering arising from local scattering fluctuations induced by random occupancies and their spatial correlations is beyond the scope of the present study.

## 3. Examples

To validate the effectiveness of Eq. (10), four disordered crystal structures with different occupancy characteristics were selected as examples. For each structure, the sum of the squared structure-factor amplitudes was calculated, and the reference result obtained from the CIF structural model was compared with the results calculated using Eq. (8) and Eq. (10).

First, the structure factors of individual reflections were calculated from the CIF files of the corresponding structures using VESTA program (Momma and Izumi, 2011). The squared moduli of the structure factors were then summed to obtain the reference values. In all calculations, the wavelength was set to $\lambda = 1.54056$ Å, the isotropic atomic displacement parameters were uniformly set to $B_{iso} = 0$, and the maximum diffraction angle was set to $2\theta_{\text{max}} = 130°$.

### 3.1 $Pb_{1.2}Ti_{0.4}Ta_{1.6}O_6$ (ICSD: 33684)

This structure exhibits two distinct types of occupational disorder. The first involves Pb and vacancies, with an occupancy of 0.6 at the Pb crystallographic site and the remaining 40% of the site being vacant. The second involves mixed occupancy of Ti and Ta at the same crystallographic site, with occupancies of 0.2 and 0.8, respectively. Therefore, this structure simultaneously contains both single-element partial occupancy and mixed occupancy by multiple elements, making it a representative example for testing the proposed correction.

### 3.2 $Ag_2Se$ (ICSD: 56991)

This structure exhibits relatively complex site-occupancy characteristics. Ag atoms are distributed over multiple Wyckoff positions, each with a relatively low occupancy of approximately 0.2. Compared with elemental substitution or vacancy disorder at a single crystallographic site, this type of partial occupancy involving multiple sites is more complex. Its influence on the calculation of scattering power is further discussed in Section 4.

### 3.3 $Fe_{0.4}Ir_{0.4}Li_{1.2}O_2$ (ICSD: 98253)

This structure was selected to examine the correction for multiple elements sharing the same crystallographic site. Fe, Ir, and Li jointly occupy one crystallographic site, with occupancies of 0.4, 0.4, and 0.2, respectively. The remaining Li atom and all O atoms occupy separate crystallographic sites. This example therefore provides a test of the treatment in which the scattering amplitudes of three elements sharing a site are weighted according to their respective occupancies.

### 3.4 $Fe_{0.2}Mg_{1.8}SiO_4$ (ICSD: 39798)

In this structure, Fe and Mg share the same crystallographic site, with occupancy factors of 0.1 and 0.9, respectively. This example was selected to examine how differences in atomic scattering factors and site occupancies affect the correction of unit cell scattering power. The corresponding effects are discussed in Section 4.

### 3.5 Calculation results and comparison

Table 1 compares the calculated results for the four structures.

**Table 1. Comparison of the unit-cell scattering power calculated using the CIF structural models, the original UCSP expression, and the modified expression.**

| | $Pb_{1.2}Ti_{0.4}Ta_{1.6}O_6$ | $Ag_2Se$ | $Fe_{0.4}Ir_{0.4}Li_{1.2}O_2$ | $Fe_{0.2}Mg_{1.8}SiO_4$ |
| --- | --- | --- | --- | --- |
| $\mathrm{S}_{CIF}$* | $2.8297 \times 10^8$ | $1.1417 \times 10^6$ | $1.4260 \times 10^6$ | $1.3694 \times 10^6$ |
| $\mathrm{S}_{UCSP}$** | $4.3198 \times 10^8$ | $3.1743 \times 10^6$ | $2.3612 \times 10^6$ | $1.4677 \times 10^6$ |
| $\mathrm{S}_{Mod}$*** | $3.0282 \times 10^8$ | $1.2298 \times 10^6$ | $1.4945 \times 10^6$ | $1.3874 \times 10^6$ |
| $\frac{\lvert \mathrm{S}_{UCSP} - \mathrm{S}_{CIF} \rvert}{\mathrm{S}_{CIF}} \times 100\%$ | 52.65% | 178.03% | 65.58% | 7.18% |
| $\frac{\lvert \mathrm{S}_{Mod} - \mathrm{S}_{CIF} \rvert}{\mathrm{S}_{CIF}} \times 100\%$ | 7.01% | 7.72% | 4.80% | 1.31% |

**Notes:**

*$S_{CIF} = \sum_H |F_H|^2$

**$S_{UCSP} = \sum_H \sum_i \left| f_{H,i} \right|^2$

***$S_{Mod} = \sum_H \left( \sum_{s \in U} \left| f_{H,s} \right|^2 + \sum_{q \in P} \left| \sum_{j \in q} w_{q,j} f_{H,q,j} \right|^2 \right)$

The calculation results show that Eq. (10) substantially reduces the deviation in the calculated unit-cell scattering power for all four structures, demonstrating the importance of accounting for site occupancies when estimating the scattering power of disordered crystals.

The remaining discrepancies between the modified UCSP results and the CIF-based reference values may arise from the approximations inherent in the UCSP formalism, particularly the neglect of cross terms between distinct crystallographic sites, as well as from the finite diffraction-angle range used in the calculations. Nevertheless, the substantial reduction in deviations observed for all four structures demonstrates the effectiveness of explicitly accounting for mixed and partial occupancies within the UCSP framework.

## 4. Discussion

The results presented above indicate that the effect of substitutional disorder on the calculated total coherent scattering power depends primarily on the differences in atomic scattering factors between the substituting elements and their respective occupancy factors. When the differences in atomic scattering factors between the substituting elements are large and the occupancy factors of the constituent elements are non-negligible, neglecting mixed-occupancy effects may lead to substantial deviations in the calculated total coherent scattering power. In such cases, the correction formula proposed in this work is important. Conversely, when the occupancy factor of one substituting element is very low, the effect of mixed occupancy may be relatively small under certain conditions. However, this cannot be determined from the occupancy factor alone, because the magnitude of the correction also depends on the differences in scattering factors between the substituting elements. Therefore, no universal occupancy threshold can be established for determining whether the correction is necessary.

A vacancy can be regarded as a special component with zero scattering power. Therefore, Eq. (10) can also be applied to structures with vacancy disorder without requiring additional theoretical treatment. Because of the large scattering contrast between an occupied site and a vacancy, vacancy disorder may lead to considerable deviations in the calculated total coherent scattering power, making its effects important to consider. This demonstrates that the proposed correction method is applicable not only to substitutional disorder involving different elements but also to crystal structures containing partial occupancies and vacancies.

It should be noted that, in the calculations performed in this work, the occupancy factors of all elements were directly taken from the corresponding CIF files. However, in structure-independent QPA based on UCSP, the complete crystal structure of the target phase is generally unknown, and accurate atomic occupancy factors are therefore not directly available. This represents a practical issue that needs to be addressed when applying the proposed correction method. For simple cases of substitutional disorder, occupancy factors can be estimated from the chemical formula when the substituting elements and their common crystallographic site are known. For example, in $Fe_{0.2}Mg_{1.8}SiO_4$, if Fe and Mg are known to share the same crystallographic site, their occupancy factors can be inferred from the stoichiometric ratios as 0.1 and 0.9, respectively. Thus, even in the absence of complete structural information, the occupancy factors required for the corrected calculation may still be estimated from the chemical formula in such cases.

In contrast, positional disorder represents a more complex situation. Antypov et al. (2025) proposed a CIF-based classification scheme for structural disorder in crystals and performed a statistical analysis of different types of disorder. Their statistical analysis of the ICSD showed that approximately 8.6% of inorganic crystal structure entries contain at least one positional disorder orbit. For such structures, the actual occupancy distribution among different crystallographic sites is generally difficult to determine from the chemical formula alone, making it difficult to obtain accurate occupancy factors for the corrected calculation. Therefore, particular caution is required when applying structure-independent QPA based on UCSP to phases with complex positional disorder, and the reliable prediction of their occupancy factors remains a subject for further investigation.

## 5. Conclusions

This work presents a modification of the UCSP formalism to account for atomic occupancy factors, addressing potential errors in calculated total coherent scattering power arising from substitutional and vacancy disorder in crystal structures. The proposed method incorporates the occupancy-weighted contributions of atomic scattering amplitudes at the same crystallographic site and extends the correction to structures with partial occupancies, including vacancies.

The modified formalism was evaluated computationally using four representative crystal structures with different types of partial and mixed occupancies. The results show that the correction can substantially improve the calculated total coherent scattering power, particularly when the substituting elements have substantially different scattering factors and their occupancy factors are non-negligible. These findings demonstrate the importance of accounting for atomic occupancy effects in UCSP calculations.

For structure-independent QPA based on UCSP, although crystallographic occupancy information for the target phase is generally unavailable, occupancy factors in cases of simple substitutional disorder may still be estimated from the elemental proportions in the chemical formula, provided that the substituting elements and their common crystallographic sites are known. For complex positional disorder involving multiple Wyckoff positions, however, the occupancy distribution among different sites generally cannot be determined from the chemical formula alone, and reliable prediction of these occupancy factors remains an open problem.

This work improves the treatment of mixed- and partially occupied crystallographic sites within the UCSP theoretical framework and provides a basis for more accurate total coherent scattering power calculations, thereby supporting the application of UCSP to quantitative phase analysis when complete structural information is unavailable.

# Acknowledgements

The authors are grateful to Professor Jiaju Li and Professor Huaiyu He at the Institute of Geology and Geophysics, CAS, for their support and encouragement.

# Funding information

The following funding is acknowledged: National Natural Science Foundation of China (grant No. 52473232 to Meng He)

# References：